# Pure-Shear Elastomeric Fracture Testing Simplified: Do We Really Need a Pristine Sample?

Mohammad Shojaeifard[1], Mattia Bacca[1*]

[1]Mechanical Engineering Department, Institute of Applied Mathematics
School of Biomedical Engineering
University of British Columbia, Vancouver BC V6T 1Z4, Canada

[*]Corresponding author: mbacca@mech.ubc.ca

## Abstract

Conventional pure-shear testing of elastomers requires two specimens: a notched one to identify the critical stretch $\lambda_c$ at crack propagation and a pristine one to characterize the elastic response. But is the pristine specimen truly necessary, or can toughness be accurately determined using only a notched specimen? Here, we propose four alternatives: (1) integration of the notched nominal stress–displacement response; (2) reconstruction of the pristine response through model fitting (using incompressible Ogden) over the first 50% of critical extension; and (3–4) two analytical estimates based on the critical nominal stress measured in the notched specimen. We test these methods on Ecoflex 00-30, Mold Star 16, and PDMS 15:1 against the conventional two-specimen reference method (0). Using pulling force normalized by the undeformed cross-sectional area of the remaining ligament, the notched and pristine stress responses closely overlap over most of the critical extension but depart near fracture. Method (2) addresses this discrepancy by extrapolating the undamaged elastic response. Methods (1) and (2) estimate toughness within 11% and 9% of the reference, respectively, while method (3) remains within 20%. Method (4), a large-stretch analytical approximation, estimates toughness within 20% of the reference for highly extensible elastomers but is not applicable to materials exhibiting relatively small critical stretches, such as PDMS. This study provides a framework for the simplified estimation of elastomeric toughness with reduced material consumption.

## Introduction

Fracture characterization of soft elastomers is essential for understanding failure in materials that undergo large, nonlinear deformations. Unlike conventional brittle solids, elastomers may sustain substantial strains before crack propagation, with fracture resistance influenced by material nonlinearity, dissipation, and specimen geometry (Creton and Ciccotti, 2016; Long and Hui, 2016). Among the available experimental configurations, the pure-shear test is particularly attractive because, under appropriate geometric conditions, the energy release rate becomes independent of crack length. This property, established in the classical work of Rivlin and Thomas (1953), has made pure-shear testing a widely used approach for determining the toughness of rubber-like materials. Nevertheless, finite specimen dimensions and three-dimensional effects can influence the measured fracture response, particularly in highly deformable elastomers (Xue et al., 2024).

In its conventional implementation, pure-shear testing requires two specimens: a pristine specimen to characterize the elastic response and a pre-cracked specimen to identify the critical stretch at the onset of crack propagation. The toughness is then obtained by evaluating the strain-energy density of the pristine specimen at the critical stretch identified from the pre-cracked one, multiplied by the undeformed specimen height. Although conceptually straightforward, this procedure requires separate measurements to determine the constitutive response and the critical fracture condition. Eliminating the pristine specimen would therefore simplify experimental characterization, particularly when specimen preparation, material availability, or testing time is limited.

Single-specimen approaches to fracture characterization are not new. Kim and Joe (1989) proposed a method for determining fracture energy from the load–displacement response of a single pre-cracked specimen, thereby avoiding separate constitutive measurements. Subsequent investigations have examined the applicability and limitations of such approaches in rubber-like materials. In particular, Shahani et al. (2017) demonstrated that the relationship between the measured work and the critical energy release rate may depend on specimen geometry, loading, and constitutive behavior, and that a unit geometric correction factor cannot generally be assumed. Torabizadeh et al. (2019) further investigated the influence of initial crack length on single-specimen fracture characterization using the J-integral approach. Related investigations have also examined the influence of stored elastic energy, dissipation, and viscoelasticity on the interpretation of pure-shear fracture measurements (Elmukashfi, 2021; Shrimali and Lopez-Pamies, 2023). These studies establish the feasibility of simplified fracture characterization while emphasizing the importance of assessing its accuracy and sensitivity to experimental conditions.

Here, we revisit single-specimen pure-shear testing by distinguishing the homogeneous nominal stress of the pristine specimen from the effective nominal stress measured in the remaining ligament of a notched specimen. We evaluate four alternatives to the conventional two-specimen reference, method (0): (1) integration of the notched response, (2) reconstruction of the undamaged elastic response through early-branch constitutive fitting, (3) an analytical toughness estimate based on the measured notched critical stress, and (4) its large-stretch asymptotic approximation. We examine the accuracy of these methods across three elastomers and different initial notch lengths, with particular attention to the limitations of identifying the Ogden strain-stiffening exponent at small critical stretches and the corresponding potential for simplified, parameter-independent approximations.

## Pure-Shear Fracture and Single-Specimen Formulation

Consider a rectangular specimen of undeformed width $W$, height $H$, and thickness $t$, containing an edge crack of initial length $a$ (Fig. 1-*right*). The remaining ligament has width $b$ and undeformed cross-sectional area $A_0$. A vertical displacement $\delta$ applied between the grips produces a nominal stretch $\lambda$, and we have

$$b = W - a, \quad A_0 = bt, \quad \lambda = \frac{h}{H} = 1 + \frac{\delta}{H} \tag{1}$$

where $h = H\lambda$ is the deformed height of the specimen. For an elastic specimen under displacement control, the energy release rate $G$ is defined as the reduction in stored elastic energy $U$ per unit increment of crack area, so that

$$G = -\frac{1}{t}\frac{\partial U}{\partial a} \tag{2}$$

In the idealized pure-shear limit, the deformation ahead of a sufficiently long crack is homogeneous and the energy release rate is independent of crack length. At crack initiation, the classical Rivlin and Thomas (1953) relation gives

$$G = H\psi, \qquad \Gamma = H\psi_c \tag{3}$$

Here, $\psi$ is the strain-energy density of the pristine sample, function of the pulling stretch $\lambda$, and $\psi_c = \psi(\lambda = \lambda_c)$ is that at the critical stretch $\lambda_c$ at the onset of crack propagation, defined by the peak in nominal stress in the notched sample response.

Let $S$ denote the nominal stress associated with homogeneous deformation of the undamaged material, as obtained from a pristine specimen. For the notched specimen, we distinguish the effective nominal stress as $S'$, defined by normalizing the measured force by the undeformed ligament area $A_0$

$$S' = \frac{F}{A_0} \tag{4}$$

On the early, predominantly elastic loading branch, $S'$ may closely approximate the homogeneous nominal stress $S$. This identification is not assumed to remain valid as deformation localizes, damage accumulates near the notch, and crack propagation approaches. Accordingly, only in the undamaged regime do we use

$$S' \approx S = \frac{\mathrm{d}\psi}{\mathrm{d}\lambda} \tag{5}$$

The conventional two-specimen (TS) reference (0) integrates the pristine stress $S$ to the critical stretch $\lambda_c$ obtained from the notched specimen. By contrast, the notched specimen integral (NSI) method (1), integrates the measured effective stress $S'$ up to the critical extension (Fig. 1-*left*), so that

$$\Gamma \approx \int_0^{\delta_c} S' \, \mathrm{d}\delta \tag{6}$$

Where $\delta_c = H(\lambda_c - 1)$. In Eq. (6), toughness is effectively given by the total strain energy at the onset of crack propagation, divided by the load-bearing cross-sectional area (Fig. 1-*right*).

The notched specimen fitting (NSF) method (2) employs a constitutive model to reconstruct the elastic response of the pristine specimen, by fitting the notched specimen response up to 50% of the critical extension triggering crack propagation. We adopt the incompressible one-term Ogden model (Ogden, 1972), whose strain-energy density is given by

$$\psi = \frac{2\mu}{\alpha^2}\left(\lambda_1^\alpha + \lambda_2^\alpha + \lambda_3^\alpha - 3\right) \tag{7}$$

where $\mu$ is the infinitesimal shear modulus and $\alpha$ is the strain-stiffening parameter. For homogeneous pure-shear deformation, the principal stretches are

$$\lambda_1 = 1, \qquad \lambda_2 = \lambda, \qquad \lambda_3 = \lambda^{-1} \tag{8}$$

Substitution into Eq. (7) gives

$$\psi = \frac{2\mu}{\alpha^2}\left(\lambda^\alpha + \lambda^{-\alpha} - 2\right) \tag{9}$$

The corresponding homogeneous nominal pulling stress, by substituting Eq. (9) into (5) is

$$S = \frac{2\mu}{\alpha}\left(\lambda^{\alpha-1} - \lambda^{-\alpha-1}\right) \tag{10}$$

Combining the classical pure-shear relation, Eq. (3), with Eq. (9) gives

$$\Gamma = \frac{2\mu H}{\alpha^2}\left(\lambda_c^{\alpha} + \lambda_c^{-\alpha} - 2\right) \tag{11}$$

Method (2) requires the determination of $\mu$ and $\alpha$, fitted by least squares to the nominal stress vs stretch law in Eq. (10), but assuming $S' \approx S$, over the stretch range $1 \leq \lambda \leq \lambda_{fit}$, where $\lambda_{fit} = 1 + 0.5\,(\lambda_c - 1)$. This interval covers the first 50% of the critical engineering extension and is selected to reduce contamination by pre-fracture damage reducing the notched sample response significantly below that of the pristine sample as can be observed in Fig. 1. Once $\mu$ and $\alpha$ are obtained, toughness estimation for method (2) is attained from Eq. (11). Unlike method (1), the fitted stored energy in (2) does not integrate the damaged portion of the measured notched curve. Thus, method (2) is expected to be more accurate, albeit its accuracy depends on the adopted constitutive model and the accuracy on the determination of the elastic constants.

The notched specimen stress (NSS) method (3) is a hybrid between methods (1) and (2) and provides a simplified analysis. Here, by equating Eq. (10), at $\lambda_c$ giving $S_c$, and (11) to eliminate the shear modulus $\mu$ we obtain

$$\Gamma = \frac{H S_c \lambda_c}{\alpha} \frac{\lambda_c^{\alpha} - 1}{\lambda_c^{\alpha} + 1} \tag{12}$$

By adopting the approximation $S_c' \approx S_c$ we can then write

$$\Gamma \approx \frac{H \lambda_c \mathrm{S}_\mathrm{c}'}{\alpha} \frac{\lambda_c^{\alpha} - 1}{\lambda_c^{\alpha} + 1} \tag{13}$$

Eq. (13) provides a simple analytical method for toughness estimation. The critical stretch $\lambda_c$ and $\mathrm{S}_\mathrm{c}'$ can be measured directly from the notched specimen, while the strain-stiffening exponent $\alpha$ may be known from previous constitutive characterization, such as uniaxial or indentation testing (Shojaeifard and Bacca, 2025). Alternatively, $\alpha$ can be estimated from the large-stretch asymptotic behavior of Eq. (10), which predicts a power-law dependence

$$S \approx \frac{2\mu}{\alpha} \lambda^{\alpha-1} \tag{14}$$

Thus, a log–log plot of nominal stress versus stretch yields an asymptotic slope of $\alpha - 1$, as illustrated in Fig. 1 (center). However, this graphical approach requires sufficiently large stretches for the asymptotic regime to be reached and is therefore primarily applicable to highly extensible elastomers.

Finally, the notched specimen stress asymptotic (NSSA) method (4) is the simplest one, and relies on the assumption that $\lambda_c^{\alpha} \gg 1$, so that Eq. (13) can be simplified to

$$\Gamma \approx \frac{H \lambda_c \mathrm{S}_\mathrm{c}'}{\alpha} \tag{15}$$

### *Small Critical Stretch*

While the large-stretch approximation underlying method (4) is not applicable at small critical stretches, methods (2) and (3) remain applicable. However, the need to exclude the near-critical response, potentially affected by damage, further restricts the stretch range available for constitutive fitting. As discussed below, this may compromise the reliable identification of the Ogden elastic constants, particularly the strain-stiffening exponent $\alpha$.

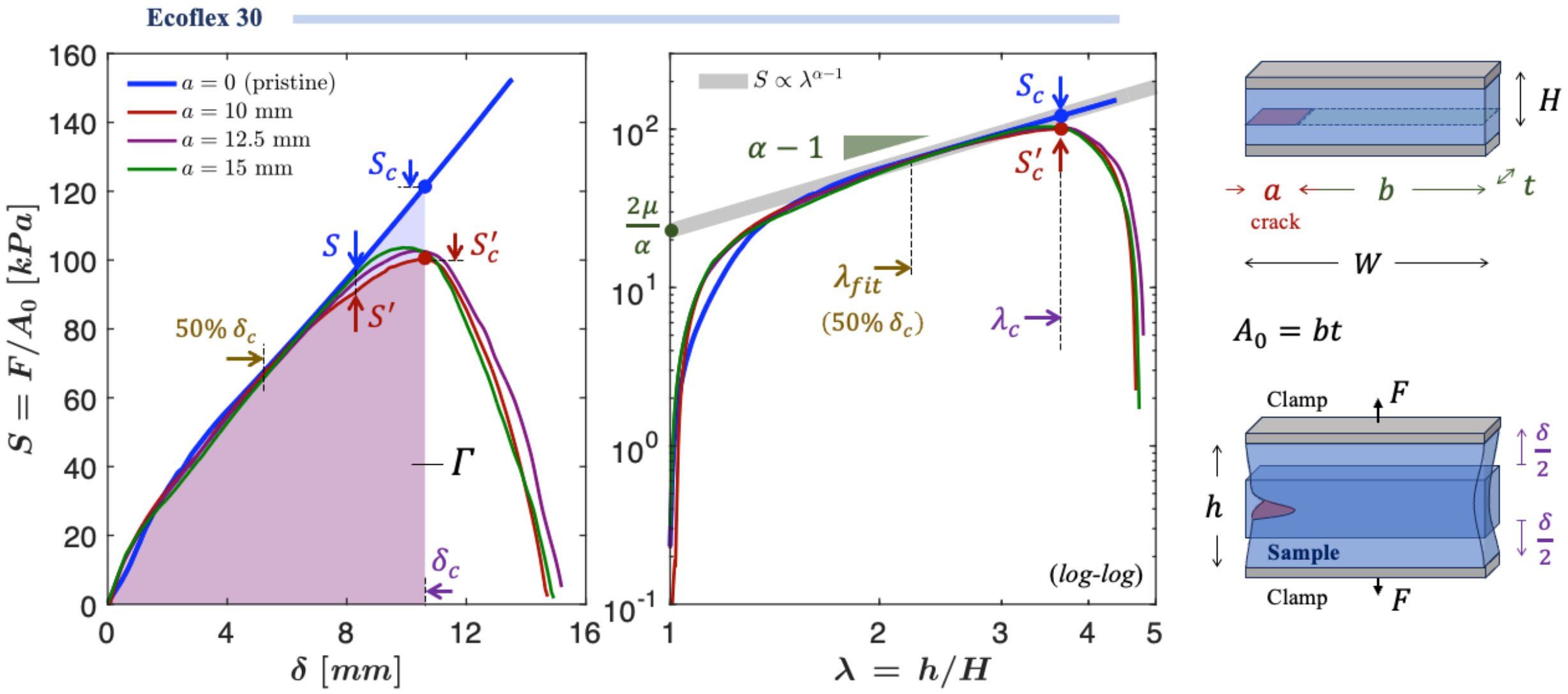

***Methods:***

0) Two-specimens (TS, reference) $\Gamma = \int_0^{\delta_c} S d\delta$

1) Notched Specimen Integral (NSI) $\approx \int_0^{\delta_c} S' d\delta$

*Small stretch*

2) $\Gamma \approx H2\mu(\ln \lambda_c)^2$

3) $\Gamma \approx H\frac{S'_c\lambda_c}{2}\ln \lambda_c$

*Large stretch*

2) Notched Specimen Fit (NSF, 50% $\delta_c$) $\Gamma \approx H\frac{2\mu}{\alpha^2}(\lambda_c^{\alpha} + \lambda_c^{-\alpha} - 2)$

3) Notched Specimen Stress (NSS) $\approx H\frac{S'_c\lambda_c}{\alpha}\frac{\lambda_c^{\alpha}-1}{\lambda_c^{\alpha}+1}$

4) Notched Specimen Stress Asymptotic (NSSA) $\approx H\frac{S'_c\lambda_c}{\alpha}$

**Figure 1**: Experimental nominal stress versus imposed displacement $\delta$ (left) and stretch $\lambda = h/H$ on logarithmic axes (center) for Ecoflex 30 pure-shear specimens with different initial notch lengths $a$, where $a = 0$ denotes the pristine specimen. The nominal stresses $S$ (pristine, blue) and $S'$ (notched, other colors) are obtained by normalizing the pulling force by the undeformed load-bearing area $A_0 = bt$, where $b = W - a$, and $W$ and $t$ are the undeformed specimen width and thickness, respectively (right). Red markers identify the critical conditions $\delta_c$, $\lambda_c$, $S'_c$ at the first fracture-induced stress peak for $a = 10\ mm$, while blue markers indicate the corresponding pristine nominal stress $S_c$. The shaded areas illustrate the toughness estimates obtained by integrating the pristine and notched responses up to $\delta_c$, corresponding to methods (0) and (1). The center plot also indicates the fitting range of method (2) and the large-stretch Ogden asymptote $S \propto \lambda^{\alpha-1}$, where $\alpha$ is the strain-stiffening exponent. The five toughness estimation methods (0–4), including their small- and large-stretch approximations, are summarized below the plots.

The Taylor expansion of strain energy density $\psi$, from Eq. (9), with respect to the logarithmic pulling true strain $\varepsilon = \ln \lambda$ gives

$$\psi \approx 2\mu(\ln \lambda)^2 + \frac{\mu\alpha^2}{6}(\ln \lambda)^4 + \mathrm{O}((\ln \lambda)^6) \tag{16}$$

from which

$$S = \frac{d\psi}{d\lambda} \approx \frac{4\mu \ln \lambda}{\lambda} + \frac{4\mu\alpha^2}{6\lambda} (\ln \lambda)^3 + \mathrm{O}\left(\frac{(\ln \lambda)^5}{\lambda}\right) \tag{17}$$

This expansion shows that the strain-stiffening exponent $\alpha$ first affects the nominal stress at third order in $\ln \lambda$. Consequently, at small stretches, $\alpha$ may be difficult to identify reliably from the stress–stretch response. However, since $\alpha$ first affects the strain-energy density at fourth order in $\ln \lambda$, uncertainty in this parameter may have a comparatively limited impact on toughness estimation at sufficiently small critical stretches. In the case of small critical stretch, a more practical approach is to truncate Eq. (16) and (17) to the leading terms independent of $\alpha$. Thus, method (2) only requires the characterization of the shear modulus $\mu$ where then

$$\Gamma \approx H\ 2\mu (\ln \lambda_c)^2 \tag{18}$$

By extracting the shear modulus $\mu$ from the leading term in Eq. (17), taking the approximation $S_c' \approx S_c$, method (3) can then rely on the simplified equation

$$\Gamma \approx H \frac{S_c' \lambda_c}{2} \ln \lambda_c \tag{19}$$

Note that method (3) now does not require the determination of any elastic constant. Nevertheless, this method remains sensitive to the approximation $S_c' \approx S_c$, which may be compromised by damage preceding crack propagation.

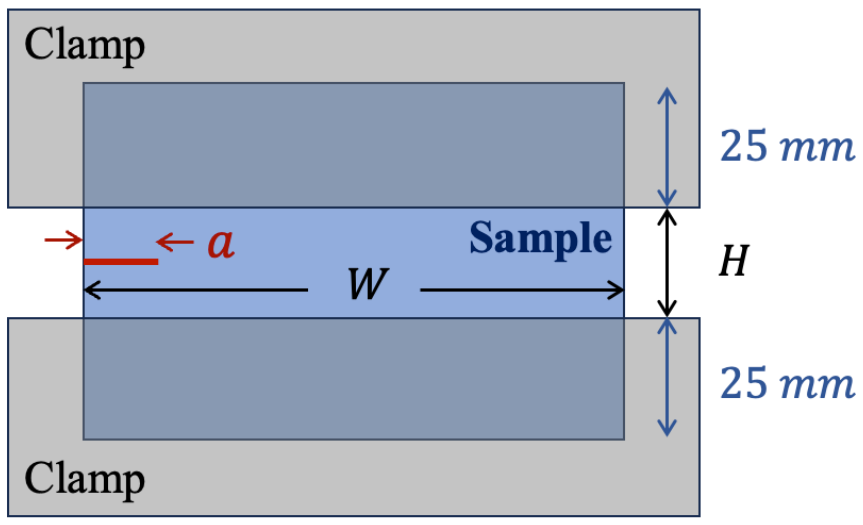

**Figure 2*:*** Schematic of the pure-shear specimen and clamping configuration. The initial gauge height $H$ is the distance between the clamps, with an additional $25\ mm$ of specimen gripped at each end, giving a total specimen height of $H + 50\ mm$. The specimen has width $W$, thickness $t$, and initial notch length $a$. The undeformed load-bearing cross-sectional area is $A_0 = (W - a)t$. Schematic not to scale.

## Pure-shear experiments

Pure-shear experiments were performed on three silicone elastomers: Ecoflex 00-30 and Mold Star 16 Fast (Smooth-On), and Sylgard 184 polydimethylsiloxane (PDMS). To prepare the Ecoflex 00-30 specimens, Parts A and B were combined at a 1:1 ratio and stirred for 3 min. The mixture was cast into molds, vacuum-degassed for 10 min, and cured at room temperature for 24 h. For Mold Star 16 Fast, equal masses of Parts A and B were weighed on a precision scale and mixed for 2 min. The mixture was vacuum-degassed for 4 min, cast into molds, and cured at room temperature for 24 h. For Sylgard 184, the base and curing agent were combined at a mass ratio of 15:1 and mixed for 4 min. The mixture was vacuum-degassed for 20 min and cured in an oven at 60 °C for 8 h. The cured PDMS specimens were held at room temperature for at least 12 h before testing.

All specimens were rectangular, with an initial width of $45\ mm$ and a thickness of $1.4\ mm$. The initial gauge height $H$, defined as the clear distance between the grips before loading, was $4\ mm$ for Ecoflex 00-30 and Mold Star 16 Fast and $5\ mm$ for Sylgard 184 PDMS. Each specimen had a $25\ mm$ gripping region at each end. These regions were bonded to rigid plates to reduce slippage during loading.

For each material, pure-shear tests were performed on pristine and edge-notched specimens, with initial notch lengths of $10$, $12.5$, and $15\ mm$. The edge notches were introduced with a razor blade to produce sharp crack tips. All tests were performed under displacement control using an Instron universal testing machine at a constant crosshead speed of $0.05\ mm\ s^{-1}$.

## Results and discussion

Conventional pure-shear testing evaluates the pristine strain-energy density at the critical stretch $\lambda_c$ identified from a notched specimen. Figure 1 compares the pristine nominal stress $S$ with the effective notch-normalized stress $S'$. The two responses closely overlap over the initial loading range but may depart as localized deformation and damage develop near the notch. Consequently, the measured notched critical stress $S'_c$ may underestimate the corresponding pristine stress $S_c$. This discrepancy affects method (1), which integrates the notched response up to $\lambda_c$, whereas method (2) attempts to reconstruct the undamaged elastic response by constitutive fitting over the first 50% of critical extension. The fitting interval is selected to minimize the influence of damage preceding crack propagation.

Methods (3) and (4), instead, approximate the undamaged critical stress using the measured notched peak $S'_c$, and therefore remain sensitive to damage-related stress reduction regardless of the accuracy of the constitutive parameters. Method (4) additionally neglects a finite-stretch correction and is applicable only when $\lambda_c^{\alpha} \gg 1$. Similarly, the large-stretch Ogden asymptote illustrated in Fig. 1 allows $\alpha$ to be estimated from the slope of a log–log stress–stretch plot, provided the undamaged loading response extends sufficiently far into this asymptotic regime.

Figure 3 compares the toughness estimates obtained from methods (1)–(4) against the conventional two-specimen reference, method (0), for all three elastomers and initial notch lengths. The relative deviations are calculated with respect to the material-specific mean reference toughness. Methods (1) and (2) provide the most consistently accurate estimates, with maximum deviations of approximately 11% and 9%, respectively. Method (1) systematically underestimates toughness, consistent with the reduction of nominal stress in the notched specimen preceding crack propagation. Method (2), instead, reconstructs the undamaged elastic response through constitutive fitting and generally reduces this discrepancy, although its accuracy remains dependent on notch length and the quality of the fitting procedure.

Method (3), which replaces the undamaged critical stress with the measured notched peak, systematically underestimates toughness, with deviations reaching approximately 19% for Ecoflex 30 and 15% for PDMS 15:1. Interestingly, the large-stretch approximation of method (4) provides better estimates for Ecoflex 30 and Mold Star 16, with deviations within approximately 11% and 4%, respectively. However, this approximation is not applicable to PDMS, whose relatively small critical stretch does not satisfy the large-stretch assumption.

The PDMS results also highlight the importance of constitutive parameter identifiability. For this material, crack propagation occurs near $\lambda_c \approx 1.35$, restricting the first 50% of critical extension used for constitutive fitting to $\lambda \lesssim 1.175$. Over this limited stretch range, the strain-stiffening exponent $\alpha$ has little influence on the measured stress response and cannot necessarily be determined reliably. We therefore adopt the leading-order, $\alpha$-independent logarithmic approximation developed in the Methods section. Remarkably, method (2) estimates PDMS toughness within approximately 5% of the reference for all three notch lengths, despite requiring only the shear modulus $\mu$. In contrast, method (3) still underestimates toughness by approximately 12–15%, demonstrating that eliminating uncertainty in $\alpha$ does not remove the error associated with using the potentially damage-reduced critical stress of the notched specimen.

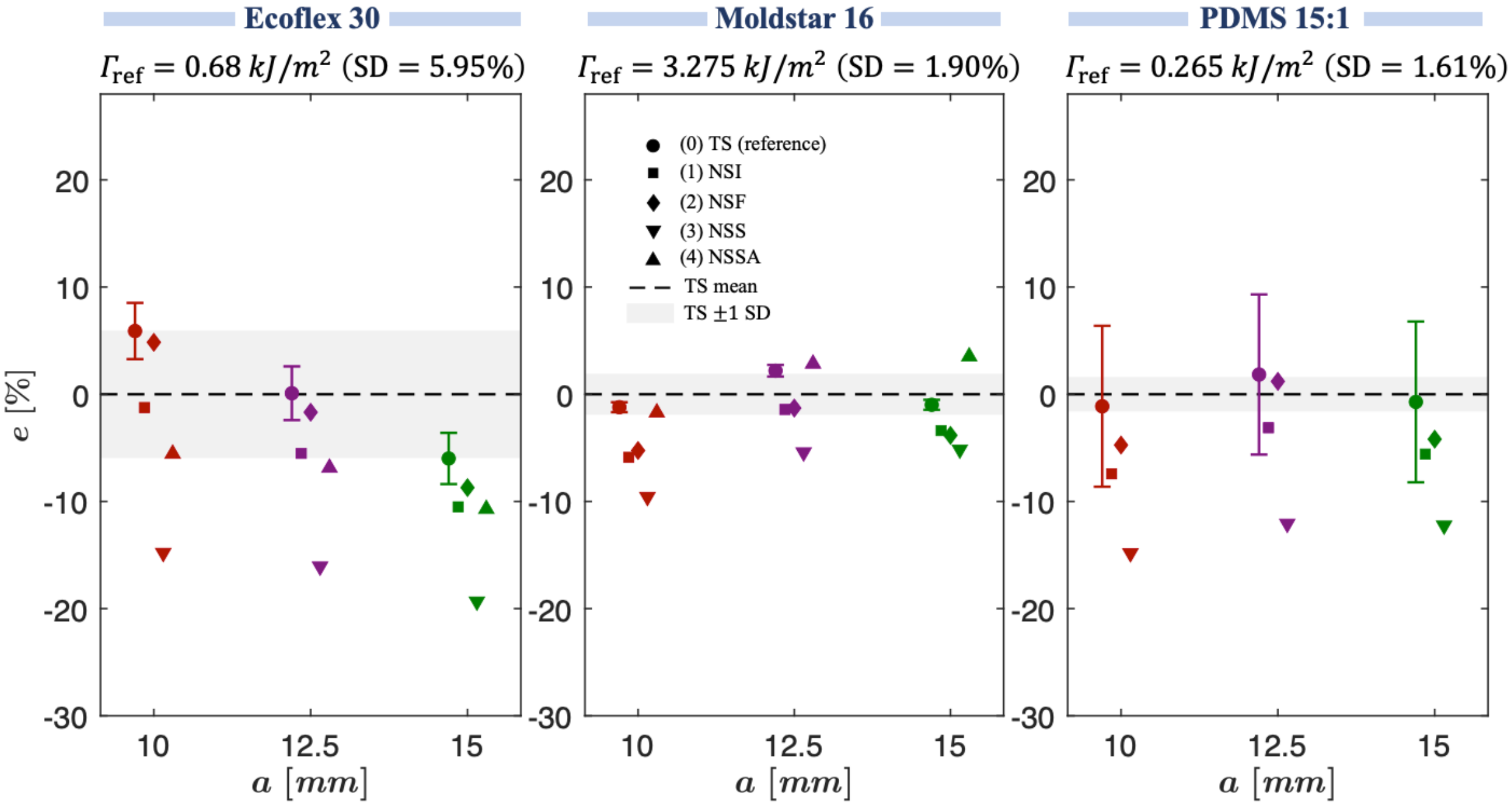

**Figure 3**: Relative deviations from the material-specific mean two-specimen toughness for Ecoflex 30, Mold Star 16, and PDMS 15:1 (left to right), plotted against initial notch length $a$. Symbols denote methods (0)–(4) (see legend): conventional two-specimen reference, notched integral, early-branch constitutive fit, critical-stress estimate, and large-stretch approximation. For PDMS, methods (2) and (3) employ the small-stretch approximations at Eq. (18) and (19) (also reported in Fig. 1-bottom), while method (4) is not applicable. The dashed line indicates zero deviation from the reference mean, and the gray band represents ±1 standard deviation. The reference means are 0.680, 3.275, and 0.265 $kJ/m^2$, respectively.

The Ogden parameters required by method (2) may also be obtained from independent constitutive characterization. However, comparison with previous uniaxial and deep indentation measurements (Shojaeifard and Bacca, 2025; Zhang and Staples, 2025), reported in Table S1, shows that while the shear modulus $\mu$ is relatively consistent across methods, the strain-stiffening exponent $\alpha$ exhibits larger variations. This is consistent with the fact that $\mu$ characterizes the small-strain response, whereas $\alpha$ describes nonlinear stiffening and may depend on the deformation range used to fit a single-term Ogden model. Consequently, using independently characterized parameters can introduce substantial errors in toughness estimation, reaching approximately 36% in the present comparison. These findings favor extracting the constitutive parameters directly from the early pure-shear response, ensuring consistency with the tested material and deformation range.

## Conclusion

We have evaluated four single-specimen toughness estimation methods against the conventional two-specimen pure-shear reference. Integration of the effective notched stress (method (1)) may underestimate toughness when localized deformation and damage reduce the load carried by the ligament before crack propagation. Constitutive fitting of the early notched loading branch (method (2)) reconstructs the undamaged elastic response and provides more accurate toughness estimates without requiring a pristine specimen. The two critical-stress approaches (methods (3) and (4)) eliminate the need to determine the shear modulus but remain sensitive to the measured notched critical stress, while method (4) additionally requires sufficiently large critical stretches.

For PDMS, which exhibits relatively small critical stretches, the Ogden strain-stiffening exponent $\alpha$ is difficult to identify reliably from the limited undamaged loading range. Nevertheless, the proposed $\alpha$-independent logarithmic approximation enables method (2) to estimate toughness within approximately 5% of the conventional reference. For the more extensible Ecoflex 30 and Mold Star 16, the full Ogden formulation provides accurate estimates. These findings demonstrate that reliable toughness estimation does not necessarily require precise identification of all constitutive parameters and establish a framework for simplifying elastomeric toughness characterization while reducing material consumption.

## Acknowledgments

This work was supported by the Natural Sciences and Engineering Research Council of Canada (NSERC) (RGPIN-2025-07085). We thank Zhenwei Ma for providing the experimental infrastructure for this investigation.

## Declaration of Generative AI and AI-assisted Technologies

During preparation of this work, the authors used OpenAI's ChatGPT to assist with manuscript editing, organization, and development and checking of data-analysis scripts. The authors reviewed and verified the resulting content and take full responsibility for the manuscript.

# *Supplementary Info*: Experimental responses of Mold Star 16 and PDMS 15:1

Figure S1 presents the experimental nominal stress–displacement and stress–stretch responses of Mold Star 16 and PDMS 15:1, complementing the Ecoflex 00-30 results reported in Figure 1 of the main text. For both materials, the responses of the notched specimens closely follow that of the pristine specimen over the initial loading range, before departing as crack propagation approaches. This behavior supports the use of the early notched response to reconstruct the undamaged elastic response through constitutive fitting, as proposed in method (2).

The two materials exhibit substantially different critical stretches, approximately 3.2 for Mold Star 16 and 1.35 for PDMS 15:1. Consequently, the large-stretch asymptotic approximation of the Ogden model is more appropriate for Mold Star 16, whereas the limited stretch range of PDMS makes identification of the strain-stiffening exponent $\alpha$ less reliable.

Table S1 compares the Ogden parameters extracted from the early notched pure-shear response with those obtained from independent uniaxial and deep indentation measurements. The shear modulus $\mu$ exhibits relatively small variations across characterization methods, whereas the strain-stiffening exponent $\alpha$ is more sensitive to the testing configuration and deformation range. This reflects the limitations of representing nonlinear elastic behavior with a single-term Ogden model. When the independently measured parameters are used to estimate toughness from the critical stretch measured in pure shear, deviations of up to 35.8% are obtained. These results support the preferential use of constitutive parameters fitted directly to the pure-shear response. For PDMS 15:1, only $\mu$ is required because the small-stretch approximation is independent of $\alpha$.

**Table S1**: Comparison of the Ogden shear modulus $\mu$ and strain-stiffening exponent $\alpha$ obtained from pure-shear testing, uniaxial tension, and deep indentation for Ecoflex 30, Mold Star 16, and PDMS 15:1. Pure-shear parameters are reported as mean ± standard deviation across the three notch lengths. Toughness errors represent the mean absolute percentage deviations from the conventional two-specimen reference when independently characterized parameters are used together with the measured critical stretches. For PDMS, toughness is evaluated using the $\alpha$-independent small-stretch approximation. Superscripts indicate the data sources: [1] present study; [2] Shojaeifard and Bacca (2025); [3] Zhang and Staples (2025). The literature PDMS shear modulus is obtained from the reported Young's modulus assuming incompressibility, $\mu = E/3$.

| Material | Characterization | $\boldsymbol{\mu}$ [$\boldsymbol{kPa}$] | $\boldsymbol{\alpha}$ | Toughness error |
| --- | --- | --- | --- | --- |
| Ecoflex 30 | Pure shear [1] | $25.9 \pm 0.9$ | $2.33 \pm 0.05$ | – |
| | Uniaxial [2] | 27.0 | 2.40 | 6.3% |
| | Deep Indentation [2] | 26.7 | 2.64 | 20.9% |
| Mold Star 16 | Pure shear [1] | $133.9 \pm 2.4$ | $2.71 \pm 0.02$ | – |
| | Uniaxial [2] | 140.0 | 3.10 | 25.8% |
| | Deep Indentation [2] | 143.3 | 3.19 | 35.8% |
| PDMS 15:1 | Pure shear [1] | $284.5 \pm 4.8$ | – | – |
| | Uniaxial [3] | 326.7 | – | 11.9% |

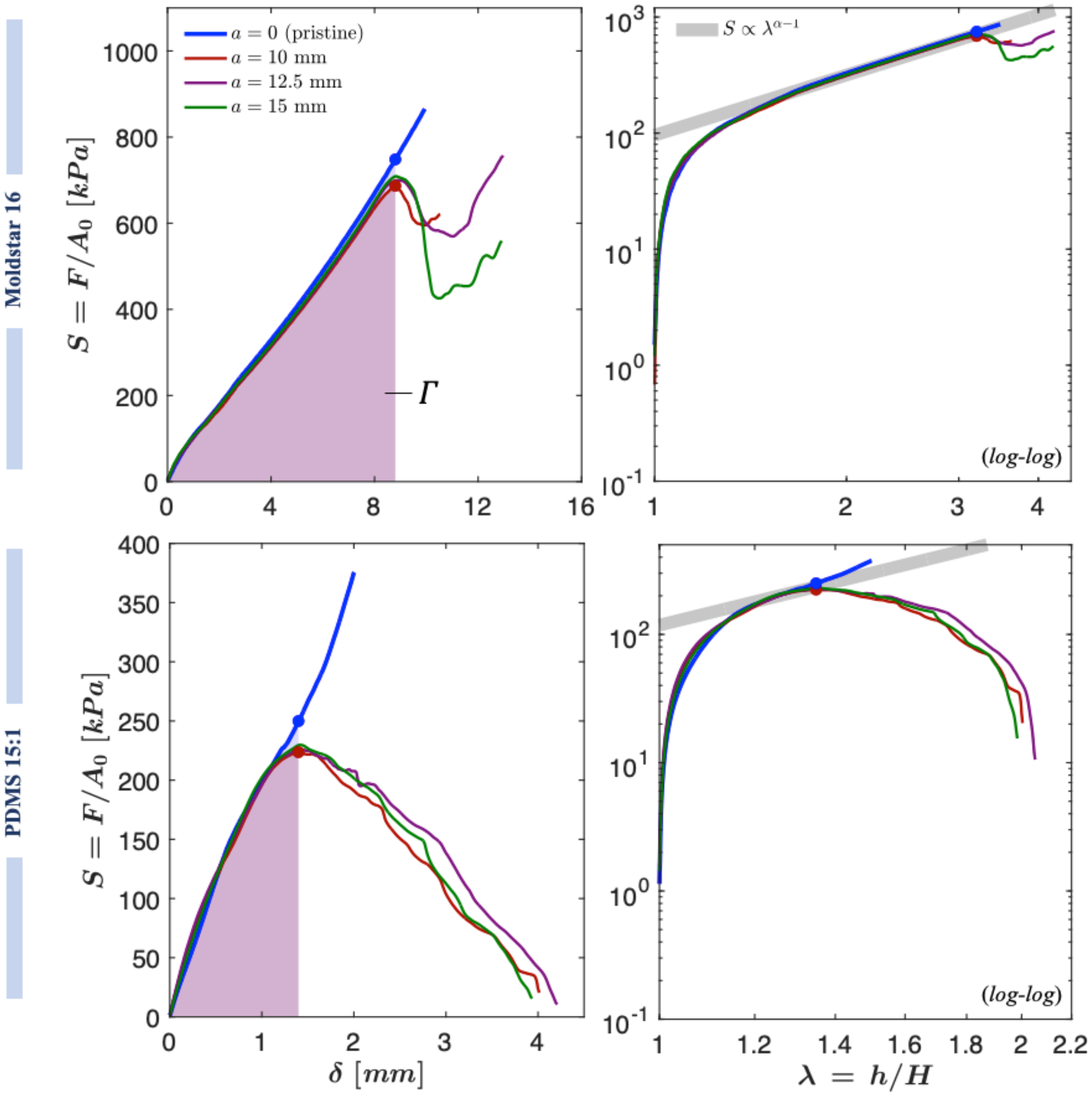

**Figure S1**: Experimental nominal stress versus imposed displacement (left) and nominal stress versus stretch on logarithmic axes (right) for Mold Star 16 (top) and PDMS 15:1 (bottom). Blue curves represent pristine specimens, while red, purple, and green curves correspond to initial notch lengths of 10, 12.5, and 15 mm, respectively. Nominal stress is calculated by normalizing the pulling force by the undeformed load-bearing cross-sectional area, accounting for the remaining ligament in notched specimens. The shaded regions indicate the area under the notched loading response up to the critical displacement. The gray lines illustrate the large-stretch Ogden asymptote $S \propto \lambda^{\alpha-1}$, fitted to the pristine specimen responses for illustration only. These fits are not used in the single-specimen toughness estimates, and the limited stretch range of PDMS makes its asymptotic exponent unreliable.